\documentclass[11pt,a4paper]{article}
\usepackage[T1]{fontenc}
\usepackage[utf8]{inputenc}
\usepackage{lmodern,microtype}
\usepackage[margin=30mm]{geometry}
\usepackage{graphicx,booktabs,amsmath,tabularx}
\usepackage{tikz}
\usetikzlibrary{positioning,arrows.meta}
\usepackage[round,authoryear]{natbib}

\usepackage{xurl}
\usepackage[hidelinks]{hyperref}
\hypersetup{
  pdftitle={Encode Alone, Compose Together: Private Depth and the Composition Gap in Latent Multi-Agent Communication},
  pdfauthor={Luís Brito and Carlos Baquero}
}

\title{Encode Alone, Compose Together: Private Depth and the Composition Gap in Latent Multi-Agent Communication}
\author{Luís Brito\textsuperscript{1} \qquad Carlos Baquero\textsuperscript{2}\\[.55em]
  \small\textsuperscript{1}Escola Superior de Tecnologia e Gestão,\\
  \small Instituto Politécnico de Viana do Castelo, Portugal\\
  \small\href{mailto:britoluis@estg.ipvc.pt}{\texttt{britoluis@estg.ipvc.pt}}\\[.25em]
  \small\textsuperscript{2}Faculdade de Engenharia, Universidade do Porto,\\
  \small and INESC TEC, Porto, Portugal\\
  \small\href{mailto:cbm@fe.up.pt}{\texttt{cbm@fe.up.pt}}}
\date{}

\newcommand{\window}{\ensuremath{W_{12:24}}}

\begin{document}
\maketitle

\begin{abstract}
When language-model agents encode documents independently, a reader can retrieve every fact it needs and still combine those facts incorrectly. We study this failure by varying how many layers three workers compute on their own before a reader processes their documents jointly. On 730 HotpotQA bridge questions, where one lookup determines the next, computing the first eight of Qwen3-4B's 36 layers independently recovers 84\% of the accuracy lost with fully independent caches. The cost depends on the question: fully independent encoding lowers accuracy by 15 percentage points on a 300-question bridge subset and by 5.25 points on 400 questions that compare two independent lookups. Paired checkout and rounding problems let us test how the reader uses the facts it retrieves. After twelve private layers, it recalls every required fact stored by the workers on 479 of 544 problems, yet gives 31 wrong totals. Reasoning over the same memory corrects all 31. With all 36 layers private, 23 of 311 fully recalled problems still go wrong, even with an 8,192-token budget. On the bridge subset, that budget likewise leaves fully independent caches 9.7 percentage points behind a joint reading of the documents.
\end{abstract}

\section{Introduction}

Several recent multi-agent systems let language models share internal state instead of text: attention caches, hidden states or learned latent messages \citep{latentmas,kvcomm,interlat,agentprimitives}. Part of the appeal is timing. An agent can encode its document as soon as the document arrives, cache the result and reuse it for every later question, without waiting for anyone else. That independence has a cost that is easy to miss. An agent that encodes its document alone, before any question exists, cannot let its representation depend on what the other agents hold.

Whether this matters depends on how the evidence fits together. Suppose three agents share the facts of one purchase. One knows that a suitcase costs \$320. Another knows that tax is 15\% and that the shop checks discount eligibility before tax. The third knows that the shop takes \$60 off any purchase of at least \$350. The suitcase does not qualify, so the buyer pays $320\times1.15=\$368$. If the shop checked eligibility after tax, the taxed price would qualify and the bill would be \$308. To get the total right, a reader has to apply a rule from one document to a price from another, at the right step of the calculation.

A reader can fail at this for two different reasons. The facts may never meet inside the network: each document was encoded without the others, so the computation that would relate them never ran. We call this an encoding-side failure. Or every fact may reach the reader intact, and the reader may still combine them wrongly, for instance by testing the threshold against the discounted price. We call this a read-side failure. The two need different remedies, and a single accuracy score cannot tell them apart.

\begin{figure}[htbp]
\centering
\begin{tikzpicture}[x=1cm,y=1cm,>=Stealth,font=\footnotesize,
 box/.style={draw,rounded corners=1.5pt,align=center,inner sep=2.5pt},
 priv/.style={box,fill=blue!7},
 joint/.style={box,fill=orange!13}]
\node[priv,minimum width=2.1cm] (w1) at (-2.4,0) {Worker 1\\price};
\node[priv,minimum width=2.1cm] (w2) at (0,0) {Worker 2\\tax and rule};
\node[priv,minimum width=2.1cm] (w3) at (2.4,0) {Worker 3\\discount offer};
\node[align=center] at (0,.78) {Each runs layers $0$ to $L-1$ alone, before the question};
\node[box,minimum width=6.9cm] (s) at (0,-1.12) {Store: a set of fragments, merged by union, sorted by key};
\foreach \w in {w1,w2,w3} \draw[->] (\w) -- (\w |- s.north);
\node[joint,minimum width=6.9cm] (r) at (0,-2.0) {Reader: layers $L$ to 35 over all fragments together};
\draw[->] (s) -- (r);
\node[box,minimum width=2.1cm] (p) at (-2.4,-3.05) {Repeat\\a stored fact};
\node[box,minimum width=2.1cm] (d) at (0,-3.05) {Answer\\directly};
\node[box,minimum width=2.1cm] (t) at (2.4,-3.05) {Reason,\\then answer};
\foreach \m in {p,d,t} \draw[->] (r.south -| \m) -- (\m);
\end{tikzpicture}
\caption{The setting. Private depth $L$ sets how many layers each worker computes without the others: $L=36$ concatenates independent caches and $L=0$ is a joint reading of the text. All three reads start from the same memory, which separates a missing fact from a fact used wrongly.}
\label{fig:system}
\end{figure}
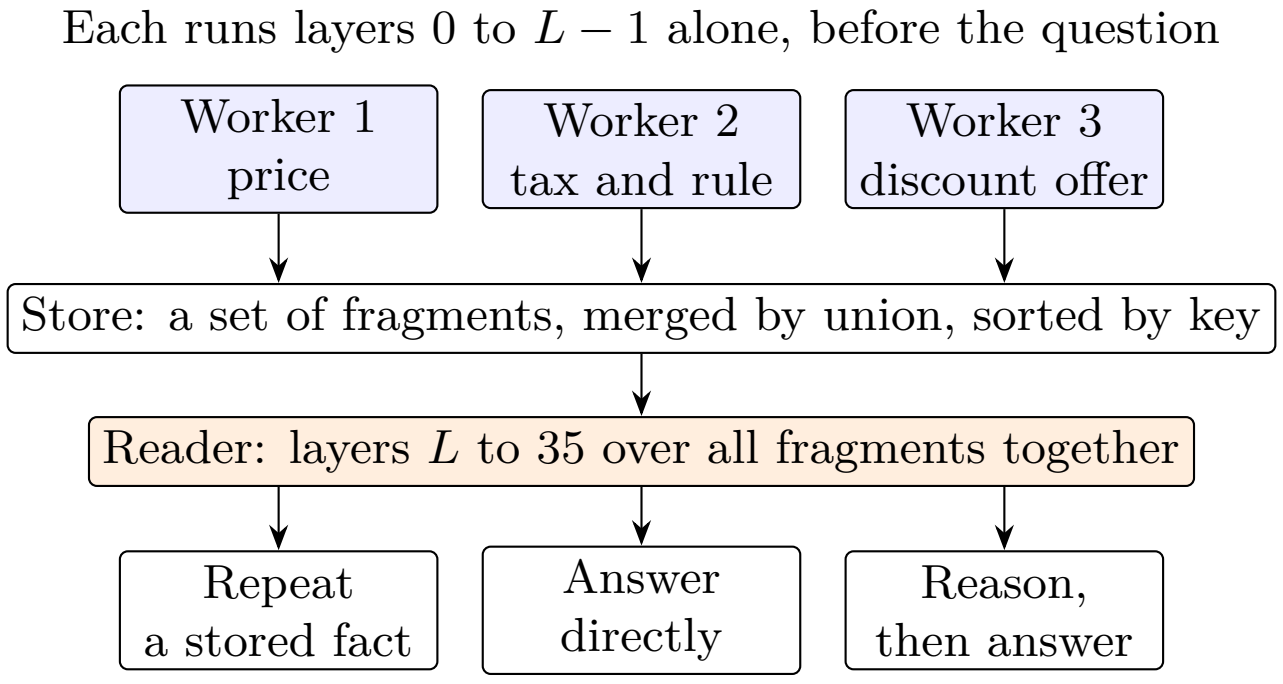

We separate them with two controls (Figure~\ref{fig:system}). The first is \emph{private depth} $L$, the number of layers that each worker runs on its own document before a frozen reader runs the remaining layers over all documents together. With Qwen3-4B, $L=36$ simply concatenates the workers' caches and $L=0$ is an ordinary joint reading of the text. The second control holds the memory fixed and changes only how the reader uses it. The reader can be asked to repeat a stored fact, to answer directly, or to reason before answering. If it repeats every fact and still answers wrongly, the error lies in combining them, and a better read of the same memory may fix it.

The experiments give four main results.
\begin{enumerate}
\item Workers can encode the first eight of 36 layers alone at little cost. On 730 HotpotQA bridge questions, depth 8 recovers 84\% of the gap between concatenated caches and joint text. Half of the benefit is gone by layers 10 to 14 and nearly all of it by layer 16 (Section~\ref{sec:depth}).
\item The cost depends on how the facts combine. When one lookup decides the next, as in bridge questions, independent encoding costs about three times as much as when the lookups are independent, as in comparison questions. Learned cache repairs did not recover the loss on held-out tasks (Sections~\ref{sec:depth} and~\ref{sec:learning}).
\item A reader can recall every fact and still get the answer wrong. With twelve private layers it recalls every operand and rule on 479 of 544 counterfactual problems, yet answers 31 of them wrongly, mostly by granting a discount below its threshold. Joint text makes 7 such errors on 498 fully recalled problems (Section~\ref{sec:order}).
\item Reasoning removes the read-side failure at intermediate depths, but not the loss from fully independent encoding. Thinking corrects all 31 errors at depth 12, while joint text gains little from the same change. With fully independent caches and 8,192 tokens, the reader still gets 7.4\% of fully recalled problems wrong, against 0.2\% for joint text, and trails it by 15.4 points on the arithmetic pairs and 9.7 on bridge questions (Section~\ref{sec:reading}).
\end{enumerate}

We do not argue that latent exchange beats text. A store of text fragments with the same merge rule converges just as reliably and composes better, so it is our reference throughout, and we make no claims about bandwidth, speed or privacy. The aim is to measure what a design that others are already building gives up, and where in the network the loss occurs.

\section{Encoding alone, reading together}
\label{sec:setting}

\paragraph{Workers and the store.}
Each of three workers receives a public preamble and one fragment of the evidence. A worker never sees the question or the other fragments. It encodes its fragment and publishes the result to a replicated store, which holds a set of fragments keyed by their content. Replicas merge by set union, and the reader builds its memory by dropping duplicates and sorting the fragments by key. \citet{canonical} show that this gives every replica a byte-identical memory, whatever the order or number of deliveries. We use their store unchanged and only re-check the property on our panels (Appendix~\ref{app:prompts}). Its role here is to fix the conditions: every memory we evaluate depends only on the set of fragments, so no worker gains from arriving first.

\paragraph{Private depth.}
Number Qwen's layers from 0 to 35. At private depth $L$, each worker sends the attention keys and values (KV) of its fragment for layers $[0,L)$, together with the residual vectors entering layer $L$. (A residual is the vector that one layer passes to the next.) The reader keeps one copy of the preamble, places each fragment at its global rotary positions in canonical order, and runs layers $[L,36)$ over the joined residuals with ordinary causal attention. From layer $L$ upward, a token in a later fragment can attend to the earlier fragments; below $L$ it cannot. At $L=36$ the reader recomputes nothing and only positions the workers' caches side by side. We call this \emph{aligned concatenation}, or \emph{concat}. At $L=0$ the residuals are token embeddings and the reader runs the whole network over them, which amounts to a joint prefill of the text. We call this \emph{joint text}. To check the implementation, we compared $L=0$ with a direct joint prefill on 50 items. It reproduced the cache and every generated token on all 50, on AMD (ROCm) and NVIDIA (CUDA) hardware and for Llama. We test $L\in\{0,8,12,16,24,36\}$.

\paragraph{A narrower intervention.}
Several planned tests use a different intermediate memory. The \emph{window} $\window$ also starts from each worker's exact layer-12 residuals, but it replays only layers $[12,24)$ jointly. It adds the difference between joint and isolated replay to the independent cache in those layers and leaves layers $[24,36)$ as they were. The window is numerically fragile. When we extended the same correction to all 36 layers, it matched joint text token for token on only 30 of 50 items, although 49 of the 50 final answers agreed. We therefore base every claim about depth on the native family above and treat the window as one more memory that sits between concat and joint text.

\paragraph{What crosses the channel.}
In every latent condition, source text and token IDs stay with the workers. The reader tokenizes the public question and may generate text of its own, such as reasoning or notes. This restriction concerns the channel and is not a privacy guarantee. At $L=0$ the residuals are token embeddings, which reveal the text, and at small $L$ they remain close to them. The window also needs each worker's hidden state, not only its cache.

\paragraph{Two gaps.}
Let $A(L,r)$ be accuracy at private depth $L$ with read mode $r$. The \emph{depth cost} at $L$ is $A(0,r)-A(L,r)$. We usually report the share of the concat-to-text difference that depth $L$ recovers, $\bigl(A(L,r)-A(36,r)\bigr)/\bigl(A(0,r)-A(36,r)\bigr)$. The depth cost mixes both kinds of failure. To isolate the read side we borrow the logic of the compositionality gap \citep{press-etal-2023-measuring}. Among the problems on which the reader correctly repeats every fact the workers stored, the \emph{composition gap} is the share it still answers wrongly. If reasoning closes the composition gap, whatever depth cost remains must come from the encoding side.

\section{Related work}
\label{sec:related}

\paragraph{Encoding in pieces.}
DeFormer processes a question and its passage separately in the lower layers and jointly in the upper ones \citep{deformer}. PreTTR precomputes document representations up to a chosen layer and finishes ranking once the query arrives \citep{prettr}. CEPE encodes chunks in parallel and lets a decoder read them through cross-attention \citep{cepe}. CoMem stores document residuals at a chosen depth and resumes computation over retrieved passages, with a depth-zero control that prices the deferred interaction \citep{comem}. These systems separate a query from its documents. We separate documents from one another, in a decoder-only reader whose workers never see the question, on tasks where one document must be read in the light of another.

\paragraph{Reusing independent caches.}
Retrieval systems that reuse caches of separately encoded passages must cope with the missing cross-attention. Parallel Context Windows lets new tokens attend across all windows, and APE rescales attention across passages \citep{ratner-etal-2023-parallel,ape}. CacheBlend recomputes a selected subset of tokens \citep{cacheblend}, and KVCOMM estimates corrections from cached examples of the same content after different prefixes \citep{kvcomm}. Block-Attention and KVLink fine-tune the reader, and both report that training recovers much of the accuracy lost to independent encoding \citep{blockattention,kvlink}. So it is already known that independent encoding loses accuracy. We add a measurement of where in depth the loss arises, on tasks built to need composition, and a test of whether it sits in the memory or in the read. Our cache repairs keep the reader frozen and are evaluated on tasks unlike their training data, which may explain why they recover less than reader fine-tuning does.

\paragraph{Latent communication between agents.}
LatentMAS passes working memory between agents \citep{latentmas}. Agent Primitives reuses cache messages for tasks such as reviewing an earlier answer \citep{agentprimitives}. Interlat transmits last-layer hidden states \citep{interlat}, and LatCom learns to compress several agents' states into a fixed set of slots \citep{latcom}. On the storage side, CanonicalMerge makes replicas that receive the same fragments assemble the same cache \citep{canonical}, and MaSRead lets a query select fragments and read them in isolation \citep{masread}. These works show that latent states can be transported and addressed; we ask what a reader can compute from them.

\paragraph{Composition in a single model.}
\citet{press-etal-2023-measuring} found that models often answer both sub-questions of a two-hop question and still miss the combined answer. \citet{hariprasad-etal-2026-structure} measure this gap when the reader must also infer how the pieces fit together. \citet{biran-etal-2024-hopping} find that early layers resolve the bridge entity of a two-hop query and later layers use it for the second hop. Our composition gap is a multi-agent counterpart of Press et al.'s measure, with recall checked by direct probes. If lookups across documents follow a sequence like the one Biran et al.\ describe, private encoding should start to hurt once it covers the layers where the first lookup would be resolved against the other document.

\section{Experimental setup}
\label{sec:methods}

\paragraph{Questions that draw on two documents.}
We use English questions from the HotpotQA distractor validation set \citep{yang-etal-2018-hotpotqa}. All ten documents for a question fit within 1,536 source tokens, and the two supporting documents go to different workers. Bridge questions chain two lookups. To say how far the studio that filmed \emph{First Knight} is from Windsor, the reader must first identify the studio and then find its location. Comparison questions combine two independent lookups. To say which of two named people went into space later, the reader can look up each date separately. We use 730 bridge questions, with a fixed subset of 300 for the full depth sweep, and 400 newly sampled comparison questions (133 with yes/no answers) whose documents do not overlap with any earlier set.

\paragraph{Problems whose rule we can reverse.}
For a sharper test we generate pairs of arithmetic problems that share all their quantities and differ only in the order of two operations. In checkout pairs, the rule says whether the discount threshold applies before or after tax, as in the suitcase example. In rounding pairs, a factory either rounds the length of one strip before multiplying by the batch size or rounds the total afterwards. The quantities and the rule are spread across the three workers. The main set has 240 pairs whose answer depends on the order (160 checkout and 80 rounding), each with its own numbers, plus 32 control pairs in which both orders give the same answer. A smaller development set of 56 checkout pairs, 48 of them order-sensitive, served in the first depth sweep. For every problem we also ask one short question per stored quantity or rule, starting from the same memory. A problem counts as \emph{recalled} if all of these are answered correctly.

\paragraph{Other tasks.}
Six synthetic task families (180 problems; Appendix~\ref{app:tasks}) test new instances of skills such as unit conversion, recipe scaling and chained machine operations. A 160-item transfer panel drawn from HotpotQA, NewsQA, HiddenBench and SILO-BENCH tests learned repairs on tasks unlike their training data \citep{trischler-etal-2017-newsqa,hiddenbench,zhang-etal-2026-silo}.

\paragraph{Readers.}
The reader is Qwen3-4B with frozen weights \citep{qwen}, run in bfloat16 with eager attention and greedy decoding. A \emph{direct} read switches off Qwen's thinking mode and allows 512 new tokens. A \emph{thinking} read switches it on and allows 2,048 tokens. We score the text after the last closing thinking tag, and an unclosed thinking block counts as wrong. A \emph{notes} read asks for short lookup notes and a calculation note before the answer, each call starting from the same cache with the earlier notes appended. We repeat the main contrasts with Llama-3.1-8B-Instruct \citep{llama31}, which has no thinking mode.

\paragraph{Scoring and statistics.}
Our primary HotpotQA score is exact match after stripping formatting such as LaTeX text wrappers from the answer (stripped EM). We also report plain EM and containment, which accepts either normalized answer as a contiguous word span of the other. We report a HotpotQA difference only when all three scores agree on its direction. Arithmetic answers are parsed from the final box. Every item stays in every denominator, including empty and truncated answers. Paired comparisons use bootstrap intervals with 10,000 draws over items or scenario clusters, and exact McNemar tests on discordant pairs. ROCm and CUDA give slightly different counts for the same setup, so each paired test uses one backend, chosen before its result was known. Ten tests were specified in advance, in three families corrected separately with Holm's method; the third, a single test, was added after the first two were complete (Appendix~\ref{app:tests}). Everything else is exploratory.

\section{How deep can workers encode alone?}
\label{sec:depth}

\begin{figure}[htbp]
\centering
\includegraphics[width=\textwidth]{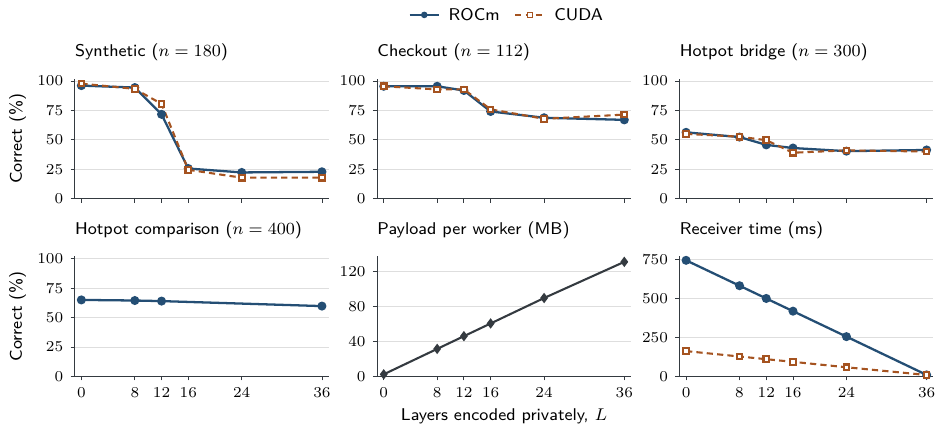}
\caption{Qwen3-4B with direct reads, as the boundary between private and joint computation moves up the network ($L=0$ is joint text, $L=36$ is concat). The first four panels give accuracy. HotpotQA uses stripped EM, and the checkout panel counts single answers on the development set. The comparison panel was run on ROCm at four depths. The last two panels give means on the 300 bridge questions. Payload counts tensor bytes per worker, including its copy of the public preamble. Receiver time covers cache placement and recomputation per question; it excludes worker encoding and answer generation.}
\label{fig:encoding-depth}
\end{figure}

The first question is how much of the network the workers can run alone. Figure~\ref{fig:encoding-depth} moves the boundary between private and joint computation up the network, and every accuracy curve has the same shape. Through depth 8 most of the benefit of joint reading survives, between 8 and 16 it drains away, and above 16 the curves are flat at the level of concat. On ROCm, eight private layers answer 170 of 180 synthetic problems, against 173 for joint text and 41 for concat, which recovers 98\% of the difference. On the checkout development set they match joint text on single answers (107 of 112) and recover 85\% on pairs. On the 300 bridge questions they recover 73\% (157 correct, against 169 and 124). On all 730 bridge questions, depth 8 answers 376 correctly, joint text 391 and concat 299, a recovery of 84\%. A rule fixed in advance chose depth 8 on the 300-question subset, as the depth nearest the midpoint between joint text and concat; on the other 430 questions it answers 219, against 222 and 175. Interpolating linearly between tested depths, accuracy is halfway from joint text to concat at layer 13.1 for synthetic problems, 14.4 for checkout and 10.1 for bridge questions (13.6, 14.2 and 12.8 on CUDA).

The backends differ in detail (at depth 12, ROCm answers 129 synthetic problems and CUDA 145), but the shape holds on both, and on the 730 bridge questions depth 8 beats depth 12 under all three scores on each. The window falls where expected, between concat and joint text, with 328 correct bridge answers; the prespecified test of that ordering passes (Holm $p=.010$).

\paragraph{What the workers send.}
Deeper private encoding moves work from the reader to the workers but enlarges what they send. On bridge questions each worker sends on average 2.3~MB of tensors at depth 0, 31~MB at depth 8, 46~MB at depth 12 and 131~MB, its complete cache, at depth 36. The same documents as text take a few kilobytes. Moving the boundary from 0 to 8 cuts the reader's mean time per question from 745 to 582~ms on ROCm and from 162 to 127~ms on CUDA. These numbers locate the trade-off; they do not make latent exchange cheaper than text.

\paragraph{Which questions pay.}
If the loss comes from computation that would relate one document to another, it should be largest when one lookup depends on the result of another. Table~\ref{tab:question-types} bears this out. On the 300 bridge questions joint text leads concat by 15.0 points, and on the 400 comparison questions by 5.25 points. The difference between the two gaps, 9.75 points (95\% CI 3.75 to 15.75), passed its prespecified test (Holm $p=.0024$) and points the same way under all three scores. The intermediate depths make the contrast plainer. On comparison questions, depths 8 and 12 come within four answers of joint text. On bridge questions, depth 12 trails joint text by 32.

\begin{table}[htbp]
\centering\small
\begin{tabular}{@{}lrrrrrrr@{}}
\toprule
Questions & $n$ & None & Concat & $L{=}12$ & $L{=}8$ & Text & Gap\\
\midrule
Bridge & 730 & -- & 299 & 341 & 376 & 391 & 12.6\\
\quad subset & 300 & -- & 124 & 137 & 157 & 169 & 15.0\\
Comparison & 400 & 171 & 239 & 256 & 258 & 260 & 5.25\\
\quad yes/no & 133 & 90 & 105 & 113 & 113 & 116 & 8.3\\
\quad name & 267 & 81 & 134 & 143 & 145 & 144 & 3.7\\
\bottomrule
\end{tabular}
\caption{Correct HotpotQA answers by question type (ROCm, stripped EM, direct reads). \emph{None} gives the reader only the question. \emph{Gap} is joint text minus concat in percentage points. Appendix~\ref{app:tests} gives the other scores.}
\label{tab:question-types}
\end{table}

We had also predicted that comparison questions would show no gap at all, within a margin of five points. That prediction failed. The 90\% interval for the comparison gap runs from 2.25 to 8.0 points (Holm $p=.596$). The gap is larger on yes/no questions (8.3 points), which have a guessing floor of 50\%, than on questions answered with a name (3.7 points). Independent lookups lose less from private encoding, then, but they do lose something. The larger loss on bridge questions is the one worth repairing, and the next section asks whether training can put back the computation that private encoding removed.

\section{Can training put the computation back?}
\label{sec:learning}

If isolated encoding leaves the caches in the wrong state, a learned correction might move them toward the joint state. We trained several such repairs with the reader frozen. Two of them were trained on questions about quantities reported by different sources. One learns to predict the joint-text keys and values from the workers' caches, and the other also matches the joint reader's next-token predictions. On 160 new quantity questions they answer 99 and 101 correctly, against 38 with the original caches. They learn what they were trained to do.

\begin{table}[htbp]
\centering\small
\begin{tabular}{@{}lrr@{}}
\toprule
Memory (frozen reader) & ROCm & CUDA\\
\midrule
Concat & 59 & 61\\
Learned: match joint cache & -- & 56\\
Learned: cache and next-token targets & -- & 50\\
Learned: swapped sources & -- & 60\\
Learned: broader quantity edits & 56 & --\\
Learned: layout-based & 59 & --\\
Learned: content-based & 60 & --\\
Replay of estimated layer-12 states & 64 & --\\
Joint text & 82 & 88\\
\bottomrule
\end{tabular}
\caption{Correct answers on the 160-item transfer panel, whose tasks differ from the repairs' training data. All rows use direct reads.}
\label{tab:repairs}
\end{table}

The skill does not transfer (Table~\ref{tab:repairs}). On the transfer panel both quantity-trained repairs score below concat, with 56 and 50 correct against 61. A repair trained on quantities swapped between sources finishes one answer behind concat (95\% CI $-7.5$ to $+6.2$ points). Repairs trained on HotpotQA and NewsQA documents, using either the layout of the fragments or their content, end within one answer of concat. The best result comes from the reader's own layers rather than from learned weights. We estimate each fragment's layer-12 states from its cache, replay layers 12 to 23 with the fragments together and apart, and add the difference to the cache. This gains five answers over concat (95\% CI $-1.9$ to $+8.1$ points), far short of joint text.

Training the reader instead of the cache is what Block-Attention and KVLink found effective \citep{blockattention,kvlink}. We tested a version of this: a reader adapted with a rank-16 update to read the workers' caches through a learned mapping and learned address tokens (Appendix~\ref{app:tasks}). On new instances of its six training families it answers 159 of 180 in thinking mode, close to the 173 of joint text with a direct read. Part of that gain comes from thinking rather than training: on concatenated caches, thinking alone raises the frozen reader from 41 to 95, about half the distance the trained reader covers. On the arithmetic pairs, which it never saw in training, the trained reader solves 194 of 240, about as many as the window (195) and well short of joint text (230).

None of these repairs closes the gap on tasks it was not trained for. If the facts never reach the reader, no change in how it reads can help; if they arrive intact, a different read might. The arithmetic pairs tell these cases apart.

\section{Facts recalled, total wrong}
\label{sec:order}

Each arithmetic pair asks the same question about the same quantities under two orders of operations, and the reader earns credit only if it gets both totals right. Because we also ask for each stored fact, we can tell a reader that has lost a fact from one that has every fact and still uses it wrongly.

The suitcase from the introduction is one of these problems. With twelve private layers, the reader correctly repeated the price, the tax rate, the discount, the threshold and the rule to test eligibility before tax. Asked for the bill, it applied the discount anyway and computed $(320-60)\times1.15=\$299$. The arithmetic was right; the decision to apply the discount was not. Allowed to think over the same cache, the reader checked that $320<350$ and returned \$368. Joint text gave \$368 directly. The reader never saw its own answers to the fact questions when it computed the bill.

\begin{table}[htbp]
\centering\small
\begin{tabular}{@{}lrrrr@{}}
\toprule
Memory and read & Pairs & Recalled & Wrong & Gap (\%)\\
\midrule
Concat & 102 & 311 & 115 & 37.0\\
Window & 195 & 404 & 40 & 9.9\\
$L=12$ & 205 & 479 & 31 & 6.5\\
$L=8$ & 216 & 490 & 22 & 4.5\\
Joint text & 230 & 498 & 7 & 1.4\\
\midrule
Concat, thinking & 189 & 311 & 37 & 11.9\\
$L=12$, thinking & 240 & 479 & 0 & 0.0\\
$L=8$, thinking & 240 & 490 & 0 & 0.0\\
Joint text, thinking & 236 & 498 & 4 & 0.8\\
\bottomrule
\end{tabular}
\caption{Qwen on the arithmetic pairs (CUDA). \emph{Pairs}: order-sensitive pairs with both answers correct, of 240. \emph{Recalled}: problems on which the reader repeated every stored quantity and rule, of 544. \emph{Wrong}: wrong or unfinished answers among those. \emph{Gap}: the composition gap, Wrong/Recalled.}
\label{tab:composition}
\end{table}

\begin{figure}[htbp]
\centering\includegraphics[width=0.76\linewidth]{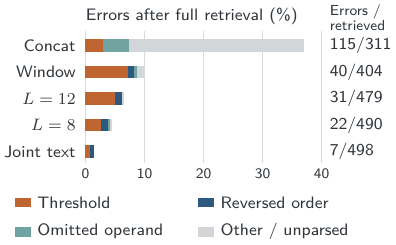}
\caption{Wrong totals among fully recalled arithmetic problems, direct reads (CUDA). Each bar is the error rate within the recalled subset for that memory, split by the calculation that produces the observed total. A total can match both an omitted operand and the reversed order.}
\label{fig:order-errors}
\end{figure}

Table~\ref{tab:composition} shows that the suitcase is not an isolated case. With direct reads, the composition gap grows with private depth: 1.4\% of fully recalled problems are answered wrongly with joint text, 4.5\% at depth 8, 6.5\% at depth 12, 9.9\% with the window and 37\% with concat. Since the recalled problems differ between memories, we also took the 381 problems that both the window and joint text recall: the window gets 36 wrong and joint text six.

The errors are not arithmetic slips. With the window, depth 8 and depth 12, the reader answers all 64 control problems correctly, where either order gives the same total. The errors instead match particular misreadings of the rule (Figure~\ref{fig:order-errors}). Of the 31 wrong totals at depth 12 after full recall, 24 equal the bill obtained by granting the discount below its threshold and six equal the bill obtained by reversing the order of operations. The window shows the same pattern, with 29 threshold errors among its 40.

Two prespecified tests confirm the failure. With the window, the reader solves six pairs that joint text misses and misses 41 that joint text solves (exact McNemar test, Holm $p=8.9\times10^{-7}$). Native depth 12, where every layer above the boundary runs jointly, is a stricter test. There, joint text solves 33 pairs that depth 12 misses, against eight the other way, a lead of 10.4 points (95\% CI 5.8 to 15.4, Holm $p=.0004$). All of this lead comes from checkout, where joint text solves 155 of 160 pairs and depth 12 solves 127; on rounding, depth 12 solves 78 of 80 and joint text 75. At depth 8 the lead shrinks to 5.8 points (19 pairs against five; 95\% CI 2.1 to 10.0), a comparison we did not prespecify.

A reader can thus hold every fact it needs and still fail to put them together.

\section{Same memory, different read}
\label{sec:reading}

\paragraph{Reasoning closes the composition gap at depths 8 and 12.}
With the depth-12 memory held fixed, Qwen solves 205 of the 240 pairs when it answers directly and all 240 when it may think first. It corrects every one of the 31 errors it made after full recall (Table~\ref{tab:composition}). Joint text improves less, from 230 to 236 pairs. Thinking therefore helps depth 12 by 12.1 points more than it helps joint text (95\% CI 7.1 to 17.5, Holm $p=.0004$). At depth 8, thinking also solves all 240 pairs. A thinking read changes both the prompt and the token budget, from 512 to 2,048 tokens, but the budget alone cannot explain the gain: no direct answer at depth 12 reached the 512-token limit.

Written notes are another reasoning step. On the development checkout pairs, notes raise the window from 39 to 47 of 48 pairs, while joint text falls from 47 to 44. The difference in gains, 22.9 points (95\% CI 12.5 to 33.3, Holm $p=.0004$), was the prespecified test, run on ROCm. Thinking gives 16.7 points (95\% CI 8.3 to 27.1). On CUDA the same comparison gives 14.6 points for both kinds of read, and the interval for notes just reaches zero (unadjusted $p=.052$). Notes are less dependable than thinking: on the synthetic families they lower joint text from 173 to 157 and depth 8 from 170 to 148 (Appendix~\ref{app:tasks}).

\begin{table}[htbp]
\centering\small
\begin{tabular}{@{}lrrrrrrrrr@{}}
\toprule
 & \multicolumn{2}{c}{Pairs /240} & \multicolumn{4}{c}{Synthetic /180} & \multicolumn{3}{c}{Bridge /300}\\
\cmidrule(lr){2-3}\cmidrule(lr){4-7}\cmidrule(l){8-10}
Memory & D & T & D & N & T & T+ & D & T & T+\\
\midrule
Concat & 102 & 189 & 41 & 19 & 95 & 99 & 124 & 131 & 143\\
Window & 195 & -- & 117 & 122 & 172 & 178 & 136 & 151 & 156\\
$L=12$ & 205 & 240 & 129 & -- & -- & -- & 137 & -- & --\\
$L=8$ & 216 & 240 & 170 & 148 & 178 & 180 & 157 & 169 & 171\\
Joint text & 230 & 236 & 173 & 157 & 177 & 179 & 169 & 170 & 172\\
\bottomrule
\end{tabular}
\caption{Correct answers when only the read changes. D: direct; N: notes; T: thinking with 2,048 tokens; T+: thinking, with reads that hit 2,048 tokens decoded again with 8,192. Pairs use CUDA; synthetic and bridge use ROCm. Bridge uses stripped EM.}
\label{tab:read-modes}
\end{table}

\paragraph{Reasoning does not replace joint computation.}
If reasoning only repairs the read, it should leave any encoding-side loss in place. Table~\ref{tab:read-modes} is consistent with this. On the synthetic families, thinking brings the window from 117 to 172 and depth 8 from 170 to 178, both level with joint text at 177. Concat rises only from 41 to 95. On bridge questions, thinking brings depth 8 from 157 to 169, level with joint text at 170, while concat moves from 124 to 131.

A thinking read can hit its token limit before it finishes, and an unfinished answer counts as wrong. This happened far more often with concat, on 48 of 300 bridge questions against nine with joint text. After seeing these counts we decoded every read that had hit the limit again with 8,192 tokens, 140 reads in all. Concat rose from 131 to 143 bridge answers and joint text from 170 to 172, a gap of 9.7 points (95\% CI 5.0 to 14.3) on which plain EM and containment agree. Even if all 15 concat reads still at the limit were correct and all four joint-text ones wrong, joint text would lead by 14 answers.

The arithmetic pairs test the fully independent memory on a task with recall probes. With thinking, concat solves 189 of the 240 pairs and joint text 236 (50 against 3 discordant pairs; lead 19.6 points, 95\% CI 14.6 to 25.0; exact McNemar $p=5.5\times10^{-12}$). Decoding again with 8,192 tokens the 50 concat reads and three joint-text reads that hit the limit, as planned, gives 202 pairs against 239, a lead of 15.4 points. On the 311 problems on which concat recalls every stored fact, thinking leaves 37 wrong answers (Table~\ref{tab:composition}), 27 of them cut off by the limit. With 8,192 tokens 23 remain (7.4\%, 95\% CI 4.6 to 10.4), against one of 498 for joint text. In one, Qwen states the 20\% tax rate on \$140 boots when asked, yet its reasoning calls the rate missing, assumes 10\% and answers \$154; joint text gives \$168.

Read together, the results support the two-failure account at depth 8, where almost all of the deficit is on the read side and reasoning removes it. With fully independent caches reasoning recovers only part of the deficit, on all three tasks, and nearly half of what remains on the pairs falls on fully recalled problems. The same read leaves no such errors at depth 12. Their cause is open: a probe shows that each fact can be read out alone, not that the reader can use the facts together.

\section{Replication with Llama}
\label{sec:llama}

We repeated the depth-8 comparison with Llama-3.1-8B-Instruct on the 300 bridge questions and the 240 arithmetic pairs. Depth 8 recovers 17 of the 27 bridge answers that separate concat from joint text, and 73 of the 83 pairs (Table~\ref{tab:llama}). The prespecified tests required two significant steps, from concat to depth 8 and from depth 8 to joint text. The first step is large on both tasks. The second is not significant: the 95\% intervals for the joint-text lead run from $-2.0$ to 8.7 points on bridge questions and from $-1.7$ to 10.0 on pairs. Neither test passes (Holm $p=.458$). The failing step, 3.3 points on bridge questions and 4.2 on pairs, is close to Qwen's remaining gap at depth 8 on the same questions (4.0 points on ROCm and 5.8 on CUDA).

\begin{table}[htbp]
\centering\small
\begin{tabular}{@{}lrrrrr@{}}
\toprule
 & \multicolumn{2}{c}{Bridge EM} & \multicolumn{2}{c}{Containment} & Pairs\\
\cmidrule(lr){2-3}\cmidrule(lr){4-5}
Memory & Direct & Reason & Direct & Reason & Direct\\
\midrule
Concat & 94 & 122 & 174 & 185 & 111\\
$L=8$ & 111 & 145 & 195 & 196 & 184\\
Joint text & 121 & 159 & 214 & 212 & 194\\
\bottomrule
\end{tabular}
\caption{Llama-3.1-8B-Instruct on 300 bridge questions and 240 order-sensitive pairs (CUDA). \emph{Reason} adds a request to reason step by step. Plain and stripped EM give the same bridge counts.}
\label{tab:llama}
\end{table}

Llama has no thinking mode, so in an exploratory run we asked it to reason step by step. The three memories gain similar amounts, partly because reasoning restores the requested answer box, and the results neither confirm nor contradict the Qwen pattern (Appendix~\ref{app:tasks}).

\section{Conclusion}

The suitcase reader could state the price, the threshold and the rule, and it still granted a discount the shop does not give. Asking it to think through the bill fixed the total without changing a single stored value. The remedy has a limit. Letting the documents meet after eight private layers kept most of the benefit of reading them together, but once all 36 layers ran in isolation, even a long reasoning budget left bridge questions almost ten points behind and some fully recalled problems wrong.

Systems that pass latent state between agents can take two lessons from this. Workers can encode the lower layers alone, but in Qwen3-4B the boundary should stay at or below layer 8 of 36, since accuracy falls between layers 8 and 16. Evaluations should also check whether a reader can use the facts it retrieves: retrieval and composition come apart, and a reasoning step repairs the second only when some layers run jointly.

\section*{Limitations}
\label{sec:limits}
We studied three workers, two decoder families and English inputs. The full depth sweep and the contrast between bridge and comparison questions use Qwen3-4B only. Llama was tested at one intermediate depth, and its reasoning condition uses a prompt rather than a native thinking mode. Where accuracy falls can depend on the model, the task and the hardware. ROCm and CUDA give different counts for the same frozen setup, most of all for the window and at depth 12, so we name the backend of every result and fixed the backend of each test in advance. The convergence of the store was checked within a fixed backend.

HotpotQA's question types give a natural contrast, but bridge and comparison questions also differ in answer type, difficulty and how much the model already knows. The arithmetic and synthetic tasks come from templates, which buys experimental control at the price of linguistic variety. A correct probe shows that a fact can be read out of the memory under that question; it does not show which facts the reader used when it computed the total. HiddenBench was inspected during development, and the activation-splice analysis in the appendix selects failures that joint text solved. The longer reasoning budget was chosen after we had seen how many reads hit the limit, so it is a sensitivity analysis, not a planned test. Our deterministic scores can miss valid paraphrases or credit a name embedded in a wrong answer. A model-based scorer failed our calibration criteria, and we collected no human judgments.

The measurements concern answer quality. Our implementation spends extra worker computation to derive content keys and sends large tensors at shallow depths. The window also needs each worker's private hidden state, and at shallow depths the transmitted residuals are close to token embeddings. None of these choices supports a claim of faster inference, lower bandwidth or privacy.

\section*{Ethical considerations}
Worker activations can reveal information about a source even when the source text never leaves the worker, and the protocol provides no confidentiality mechanism. Opaque latent messages are also harder to audit than text. We used existing benchmark documents and generated arithmetic problems, and collected no data from people. We used AI assistance to implement experiments, analyze outputs and draft the manuscript.

\bibliographystyle{plainnat}
\bibliography{references,systems}

\clearpage
\appendix
\section{Tests and scoring}
\label{app:tests}

\paragraph{Prespecified tests.}
We fixed ten tests before seeing their results, in three families (Table~\ref{tab:tests}). The first family was set before the first round of experiments. It contains three ordering tests, which require both adjacent steps to favor the more joint memory: concat, window and joint text for Qwen on 730 bridge questions, and concat, depth 8 and joint text for Llama on bridge questions and on arithmetic pairs. For an ordering test we apply the Holm correction to the larger of the two exact McNemar probabilities. The family also contains the window-versus-text test on the arithmetic pairs and the notes interaction on the development pairs. The notes interaction was assigned to ROCm in advance; we report the CUDA replication beside it in the main text. The window comparison on the 544 arithmetic problems was planned for ROCm but ran entirely on CUDA, and we note this as a deviation from the plan. The second family was fixed after the first was complete and before any of its experiments started. The third family holds one test: with thinking, joint text solves more arithmetic pairs than concat. We added it after the first two families were complete and fixed it before generating any of its answers. Its plan also fixed in advance that every thinking read reaching 2,048 tokens would be decoded again with 8,192 tokens, as a sensitivity analysis.

\begin{table}[htbp]
\centering\small
\setlength{\tabcolsep}{4pt}
\begin{tabularx}{\linewidth}{@{}l>{\raggedright\arraybackslash}Xlrrl@{}}
\toprule
Family & Hypothesis & Backend & Raw $p$ & Holm $p$ & Outcome\\
\midrule
First & Qwen, 730 bridge questions: concat $<$ window $<$ joint text & ROCm & .0035 & .010 & passes\\
 & Arithmetic pairs: window $<$ joint text & CUDA & $1.8\times10^{-7}$ & $8.9\times10^{-7}$ & passes\\
 & Notes help the window more than joint text & ROCm & $\le10^{-4}$ & $\le4\times10^{-4}$ & passes\\
 & Llama, bridge questions: concat $<$ depth 8 $<$ joint text & CUDA & .260 & .458 & fails\\
 & Llama, arithmetic pairs: concat $<$ depth 8 $<$ joint text & CUDA & .229 & .458 & fails\\
\midrule
Second & Arithmetic pairs, direct reads: depth 12 $<$ joint text & CUDA & $1.1\times10^{-4}$ & $4\times10^{-4}$ & passes\\
 & Thinking helps depth 12 more than joint text & CUDA & $\le10^{-4}$ & $4\times10^{-4}$ & passes\\
 & Comparison: concat within $\pm5$ points of joint text & ROCm & .596 & .596 & fails\\
 & Concat-to-text gap larger on bridge than on comparison & ROCm & .0012 & .0024 & passes\\
\midrule
Third & Arithmetic pairs, thinking: concat $<$ joint text & CUDA & $5.5\times10^{-12}$ & $5.5\times10^{-12}$ & passes\\
\bottomrule
\end{tabularx}
\caption{The ten prespecified tests. Ordering tests require both adjacent steps to favor the more joint memory and use the larger of the two exact McNemar probabilities. The equivalence test uses the larger of its two one-sided probabilities.}
\label{tab:tests}
\end{table}

\paragraph{Definitions for the second family.}
Let $A_{L,r}$ be the fraction of the 240 order-sensitive pairs with both answers correct at depth $L$ under read $r$. The depth-12 test compares direct reads at depths 0 and 12 with an exact McNemar test. The extra benefit of thinking at depth 12 is
\[
 (A_{12,t}-A_{12,d})-(A_{0,t}-A_{0,d}),
\]
where $d$ is a direct read and $t$ a thinking read. We resample whole pairs within checkout and rounding; each pair has its own numerical scenario. For one-sided bootstrap tests we center 10,000 draws on the null, count ties, and add one to both the tail count and the number of draws, so the smallest attainable value is $10^{-4}$. The equivalence test shifts the paired concat-minus-text difference on comparison questions to each margin, $-0.05$ and $+0.05$. Equivalence requires the 90\% percentile interval to lie strictly inside the margins and the larger one-sided probability to pass the Holm correction. For the difference between question types we resample within the bridge and comparison panels separately, keeping the answers to each question together. Before running the depth-12 reads we decoded joint text again in the same code and required at least 95\% token agreement with the earlier joint-text reads; all 544 matched exactly. For the third family we decoded joint text again, directly and with thinking, under the same requirement; all 544 direct and all 544 thinking reads matched the earlier ones exactly. Fresh recall probes on concat classified all 544 problems as the earlier probes had.

\paragraph{Scoring HotpotQA.}
We remove LaTeX wrappers and spacing commands from the extracted answer, then apply HotpotQA's normalization of case, punctuation, articles and whitespace. Containment accepts either normalized answer as a contiguous word sequence in the other. Yes/no answers must match exactly. Plain EM misses correct answers wrapped in \texttt{\textbackslash text\{\}}. Stripping the wrapper adds 32 answers for joint text and 21 for concat, so it widens the joint-text lead. We chose stripped EM as the primary score after examining the bridge answers and before varying private depth. Table~\ref{tab:bridge-bracket} gives every score on the 730 bridge questions. On the 400 comparison questions, joint text, depth 8 and concat score 222, 222 and 217 by plain EM, 260, 258 and 239 by stripped EM, and 285, 282 and 268 by containment.

\begin{table}[htbp]
\centering\small
\setlength{\tabcolsep}{4pt}
\begin{tabular}{@{}lrrrrrrr@{}}
\toprule
Memory and read & EM & \shortstack[r]{Stripped\\EM} & Containment & \shortstack[r]{Token\\F1} & \shortstack[r]{At\\cap} & \shortstack[r]{Missing\\box} & \shortstack[r]{Malformed\\box}\\
\midrule
Concat & 278 & 299 & 404 & 0.520 & 4 & 21 & 0\\
Window & 310 & 328 & 450 & 0.570 & 7 & 25 & 0\\
Window + notes & 338 & 343 & 458 & 0.617 & 0 & 1 & 0\\
Private depth 12 & 314 & 341 & 470 & 0.593 & 2 & 12 & 0\\
Private depth 8 & 342 & 376 & 495 & 0.631 & 0 & 2 & 0\\
Joint text & 359 & 391 & 522 & 0.665 & 0 & 1 & 0\\
\bottomrule
\end{tabular}
\caption{All 730 bridge questions on ROCm. Scores are counts except mean token F1. Direct reads and the final read after notes have a 512-token cap. Joint text leads concat by 12.6 points under stripped EM (95\% CI 9.7 to 15.5).}
\label{tab:bridge-bracket}
\end{table}

\paragraph{The failed model-based scorer.}
We evaluated two automatic judges on 8,460 generated answers. Positive controls were candidates that matched their reference under stripped EM. Negative controls paired a candidate with a mismatched reference. We required at least 95\% recall and 95\% specificity from each judge and agreement of $\kappa\geq .70$ between them. Mistral-7B-Instruct-v0.3 reached 99.4\% recall and 94.9\% specificity. OLMo-2-7B-Instruct reached 46.9\% and 100\%. Agreement on the mismatched references was $\kappa=.20$. Since the judges failed the criteria, all reported results use the deterministic scores.

\section{Additional diagnostics}
\label{app:tasks}

\paragraph{Six synthetic families.}
Each family contributes 30 test problems, ten from each of three held-out draws. The trained and frozen readers receive the same fragments in the same order and the same underlying question, with prompts suited to each system. In the inventory task the reader combines a table of point values, a table of size multipliers and the count of each token in a collection. The unit problems require two conversions between fictional units, and the machine problems pass an initial count through two successive multiply-and-add stages. Table~\ref{tab:families} gives the results by family. Concat solves none of the age, inventory or machine problems.

\begin{table}[htbp]
\centering\small
\begin{tabular}{@{}lrrrrr@{}}
\toprule
Family & Concat & Window & Notes & Trained & Text\\
\midrule
Age equations & 0 & 4 & 25 & 23 & 30\\
Group discount & 19 & 25 & 18 & 29 & 29\\
Inventory score & 0 & 8 & 7 & 23 & 24\\
Unit conversion & 6 & 24 & 22 & 27 & 30\\
Recipe scaling & 16 & 29 & 29 & 30 & 30\\
Machine stages & 0 & 27 & 21 & 27 & 30\\
\midrule
Total & 41 & 117 & 122 & 159 & 173\\
\bottomrule
\end{tabular}
\caption{Correct answers out of 30 per family. Concat, window and joint text use the frozen direct reader on ROCm. Notes use the window with 96 tokens per note. The trained reader uses thinking mode.}
\label{tab:families}
\end{table}

\paragraph{Note length.}
Notes help or hurt depending on the task. Raising the allowance per note from 96 to 512 tokens takes the window from 18 to 27 correct answers on 30 discount problems, and from 25 down to 19 on 30 age-equation problems. With longer notes the errors move into the notes themselves: a link between facts is dropped, or a needed fact is wrongly reported as missing.

\paragraph{Trained latent reader.}
Each worker generates four latent steps. The receiver orders the workers' blocks by their attention to the question, applies a learned affine map to the keys and values of each slot, and inserts eight learned address tokens per block. The reader is adapted with a rank-16 update. On the six synthetic families we sample at temperature 0.6 with top-$p=0.95$, the settings of the original runs; on the arithmetic pairs we use greedy decoding. The trained reader answers 487 of the 544 arithmetic problems correctly, and 44 of its responses reach the token cap. On a separate 65-question HiddenBench set inspected during development, scoring the selected choice credits the trained reader with 25 answers and joint text with 38. When the same architecture was trained with broader data, grounded reasoning traces or learned workers, each variant gained a narrow skill and lost accuracy elsewhere.

\paragraph{Transfer panel.}
The 160-item panel for cache repairs contains 32 bridge and 32 comparison questions from HotpotQA, 48 distributed-evidence choices from HiddenBench, 32 NewsQA questions and 16 adapted SILO-BENCH items \citep{hiddenbench,trischler-etal-2017-newsqa,zhang-etal-2026-silo}. For SILO-BENCH we group the inputs into three workers and score the complete final answer, including structured responses. The intervals resample 152 clusters within the five task groups. A learned middle-layer adapter, trained separately, ties concat at 52 correct on its own 72-question set.

\paragraph{Replacing a band of activations.}
We selected 32 cases in which joint text succeeded and a learned content repair failed. Replacing the repaired keys and values with joint-text activations in layers $[12,24)$ recovered 20 correct answers. Replacing only the lower twelve layers recovered four, and only the upper twelve recovered five. Within the middle band, keys alone recovered twelve and values alone five. Replacing all three bands recovered 29. This diagnostic uses privileged joint activations on selected failures, so it only suggests where the missing computation lies. The depth sweep in Figure~\ref{fig:encoding-depth} measures the effect of private depth without selecting on the answer.

\paragraph{Retrieving three operands.}
Before building the arithmetic pairs we asked for each of three quantities from different reports and then, separately, for their sum. On a validation set, a replay repair trained for diversity returned all three operands on 58 of 60 queries but added them correctly on only 14 of those 58. Joint text returned all three on 59 and added them correctly on 55. The 60 queries reused 20 edited stores from four scenarios. On a separate held-out set, a different replay model retrieved all operands on 16 of 90 queries and got ten of those sums right. This was the first sign of the read-side failure, and the arithmetic pairs replace it as the main evidence.

\paragraph{Llama with step-by-step reasoning.}
Llama has no thinking mode, so we asked it to reason step by step before giving its boxed answer. Under EM, joint text gains 38 bridge answers, depth 8 gains 34 and concat 28, and the intervals for the differences in gains all include zero. Part of the gain is formatting: with joint text, 83 direct answers omit the requested box, against nine after reasoning. Under containment, which ignores the box, concat gains 11 answers, depth 8 gains one and joint text loses two. Of the 300 reasoning answers, 32 reach the 2,048-token limit with concat, 19 at depth 8 and eight with joint text.

\paragraph{When a counterfactual changes the layout.}
Editing a fragment changes its content key and can move it in the canonical order. In the development checkout set, 34 of the 48 order-sensitive pairs kept the price, tax and discount fragments in the same relative order across both versions. The window solved 27 of these pairs and joint text all 34. Among the 22 stable-layout pairs whose rule appeared in a fragment, the counts were 16 and 22. This subgroup analysis is exploratory; the tests include every pair.

\section{Prompts and delivery checks}
\label{app:prompts}

\paragraph{Prompts.}
The Qwen system preamble asks the reader to answer from the supplied source facts and to keep observations from different reports distinct. Each worker receives this preamble, a fragment delimiter and its source. The direct question asks for the final answer in a box and includes \texttt{/no\_think}. The thinking condition replaces it with \texttt{/think}. When a response contains a closing thinking tag we score only the text after the last one; a response with no thinking tags is scored in full.

For notes on arithmetic problems, the first prompt asks the reader to list the quantities and relationships it needs, keep each value with its unit, and name any missing facts. The second adds that note and asks the reader to check the facts against the source and write out the calculation in order. The final prompt includes both notes and the original question. On bridge questions the two notes identify the bridge entity and then the requested fact about it. Each note is capped at 96 tokens except in the 512-token follow-up. For every Llama reasoning condition we append the instruction \emph{Reason step by step using the source facts before giving your final boxed answer} before the assistant header.

\paragraph{Delivery checks.}
We varied arrival order, repeated deliveries and the grouping of merges across nine schedules. On CUDA all nine produced the same readout in each of 1,920 frozen-reader cases and 120 trained-reader cases. Two independent CPU processes also produced byte-identical memories in 496 comparisons on development items and training stores. These checks hold the numerical backend fixed, because different hardware can change the stored values and therefore the content keys that decide the order of fragments.

\section{Software, compute and data}
\label{app:resources}

The private-depth experiments used bfloat16 weights, eager attention, a batch size of one and Transformers 4.55.4. The AMD workstation used Radeon 8060S graphics, ROCm 7.2 and PyTorch 2.9.1. The NVIDIA server used two L40S GPUs, CUDA 12.8 and PyTorch 2.11.0; each item ran with all its conditions on a single GPU.

\paragraph{Compute.}
On CUDA, varying private depth on the arithmetic pairs took 13.99 GPU-hours, the window comparison on the same problems 3.66, the direct Llama reads 2.42 and Llama's reasoning reads 2.45, including cache construction. On ROCm, the reader comparison with notes and thinking took 40.66 GPU-hours, the depth sweep 7.70 for answers and 0.42 for cache placement and replay, the 400 comparison questions 3.84, and the longer reasoning budget for 140 reads 15.97. These figures exclude training, pilot runs, model loading and idle time.

\paragraph{Data and licenses.}
HotpotQA distributes its development set and processed Wikipedia corpus under CC BY-SA 4.0 \citep{yang-etal-2018-hotpotqa}. HiddenBench carries the MIT license. NewsQA distributes questions and answers separately from the CNN stories, which remain CNN's property.\footnote{\href{https://hotpotqa.github.io/}{HotpotQA release}, \href{https://huggingface.co/datasets/YuxuanLi1225/HiddenBench}{HiddenBench dataset card} and \href{https://github.com/Maluuba/newsqa}{NewsQA release}.} Qwen3-4B and Mistral-7B-Instruct-v0.3 use Apache 2.0. Llama-3.1-8B-Instruct uses the Llama 3.1 Community License. OLMo's model card lists Apache 2.0 with additional Gemma terms for the instruction-tuned model.\footnote{\href{https://huggingface.co/Qwen/Qwen3-4B/blob/main/LICENSE}{Qwen license}, \href{https://huggingface.co/meta-llama/Llama-3.1-8B-Instruct/blob/main/LICENSE}{Llama license}, \href{https://huggingface.co/mistralai/Mistral-7B-Instruct-v0.3}{Mistral model card} and \href{https://huggingface.co/allenai/OLMo-2-1124-7B-Instruct}{OLMo model card}.}

\end{document}